\documentclass[reprint,amsmath,amssymb,aps,pra]{revtex4-2}

\newif\ifshowfiniteN
\showfiniteNtrue  

\usepackage[T1]{fontenc}
\usepackage[utf8]{inputenc}

\usepackage{graphicx}
\usepackage{bm}
\usepackage{mathtools}
\usepackage{xcolor}

\usepackage[colorlinks=true,allcolors=blue]{hyperref}
\usepackage[final,defaultcolor=blue!60!black,authormarkup=none]{changes} 
\definechangesauthor[name={Omri}, color=purple!80!black]{OG}

\graphicspath{{figures/}{./}}

\DeclareMathOperator{\Tr}{Tr}

\newcommand{\MW}[1]{#1}
\newcommand{\MK}[1]{#1}
\newcommand{\revision}[1]{#1}
\newif\ifshowtechnicaledits
\showtechnicaleditsfalse
\newcommand{\TechEdit}[1]{#1}

\showtechnicaleditsfalse
\showfiniteNfalse
\newcommand{\New}[1]{{\ifshowtechnicaledits\color{red}\else\color{.}\fi#1}}

\ifshowfiniteN
  \newcommand{\FiniteN}[1]{{\color{red}\hypersetup{linkcolor=red,citecolor=red}#1}}
\else
  \newcommand{\FiniteN}[1]{{#1}}
\fi
\newcommand{\FiniteNeq}{\mathrel{\FiniteN{=}}}

\begin{document}

\title{\replaced[id=OG]{D}{Universal mean d}ensity of zero-energy conical intersections in chiral random-matrix fields}

\author{Or Swartzberg}%
\email{or.swartzberg@mail.huji.ac.il}
  \altaffiliation{The Racah Institute of Physics, The Hebrew University of Jerusalem, Levin Building, Sderot Magnes, Jerusalem 919040, Israel.}%

\author{Mario Kieburg}%
\email{m.kieburg@unimelb.edu.au}
  \altaffiliation{School of Mathematics and Statistics, University of Melbourne, 813 Swanston Street, Parkville, Melbourne VIC 3010, Australia.}%

\author{Michael Wilkinson}%
\email{m.wilkinson@open.ac.uk} 
  \altaffiliation{School of Mathematics and Statistics, The Open University,
Walton Hall, Milton Keynes, England}%

\author{Thomas Guhr}%
\email{thomas.guhr@uni-due.de}
  \altaffiliation{Fakult\"at f\"ur Physik, Universit\"at Duisburg--Essen, Lotharstr. 1, Duisburg 47057, Germany.}%

\author{Omri Gat}%
\email{omrigat@mail.huji.ac.il}
  \altaffiliation{The Racah Institute of Physics, The Hebrew University of Jerusalem, Levin Building, Sderot Magnes, Jerusalem 919040, Israel.}%

\date{\today}

\begin{abstract}
Conical intersections are generic spectral singularities in
parameter-dependent quantum systems. In complex or chaotic systems their
density may be estimated by comparison with an appropriate random matrix model. 
Here we calculate the mean density of zero-energy conical intersections in two-parameter
Gaussian random-matrix fields in symmetry class AIII.  
Chiral symmetry pins the relevant degeneracies to zero energy, where they
occur precisely when the determinant of the off-diagonal block of the
Hamiltonian vanishes.  Using a version of the Kac-Rice method 
for counting singular points, we derive the \FiniteN{exact} mean \deleted[id=OG]{unsigned}
density of these zeros for a general smooth Hermitian covariance kernel.
 The result is a product of three terms: there is a factor characterising 
a \deleted[id=OG]{fundamental} model constructed from \added[id=OG]{\TechEdit{uncorrelated}} Ginibre matrices, 
and two factors depending upon the correlation function of our specific model. 
One of these factors is a geometrical scaling. The other, depending 
upon a parameter $\epsilon$, is required when the correlation is complex \replaced[id=OG]{Hermitian}{Hermitean}\added[id=OG]{, and controls the asymmetry between positive and negative intersections}.
\MW{We also determine the fraction of degeneracies with positive and negative indices.}
\end{abstract}

\maketitle

\section{\label{sec:introduction}Introduction}

Conical intersections\TechEdit{, also known as Dirac points,} are fundamental spectral singularities of
parameter-dependent \replaced[id=OG]{\TechEdit{quantum}}{quantum} systems \MK{and can be found in insulators~\cite{HasanKane2010_TI_RMP}, acoustics~\cite{Yang2015PRL}, photonics~\cite{Ozawa2019RMP}, magnons~\cite{McClarty2022ARCMP}.}  \replaced[id=OG]{In quantum mechanics, t}{T}hey occur when two energy levels meet
as external parameters are varied, and they play a central role in many areas
of physics, including molecular dynamics, geometric phases, condensed-matter
systems, and the topological classification of Hamiltonians~\cite{vonNeumannWigner1929_AdiabaticEigenvalues,
BerryWilkinson1984_ProcRSocA_Diabolical,
Yarkony1996RMP,
HasanKane2010_TI_RMP,
Chiu2016RMP}.

\MK{In homogeneous (translationally invariant)} or otherwise integrable systems,
\replaced[id=OG]{intersections}{degeneracies} can often be understood from a microscopic description, for
example through band crossings in momentum space.  In disordered or chaotic
systems, however, conical intersections retain their physical significance
but are no longer organized by a simple band structure or by good quantum
numbers.  The goal is therefore to formulate a \MK{probabilistic toy model} in which the density of conical
intersections is obtained from the symmetry class and the local correlations
of the Hamiltonian field \MK{in terms of an ensemble}, rather than from a specific microscopic model.

Random-matrix theory provides a natural framework for addressing this
question.  In complex or chaotic systems, the detailed microscopic
Hamiltonian is replaced by an ensemble constrained only by the relevant
symmetries.  The success of this approach rests on universality: many local
spectral statistics, and in appropriate settings also eigenvector statistics,
depend only on the symmetry class rather than on microscopic details~\cite{BohigasGiannoniSchmit1984_PRL,
GuhrMullerGroelingWeidenmuller1998_PhysRep,
Mehta2004_RandomMatrices}.
When external parameters are varied, this leads to parameter-dependent
random-matrix fields, whose local correlations encode how the Hamiltonian
changes in parameter space~\cite{Wilkinson1988_LandauZenerDissipation,
Aus+92,
SimonsAltshuler1993_PRL_VelocityCorrelations,
BeenakkerRejaei1994_ParametricCorrelations}.
The question addressed here is whether the same principle can be used to
determine the density of conical intersections directly from symmetry and
from the covariance structure of the random field. \MK{Actually, we aim even further and want to resolve the orientation of the cones, which is the winding of the corresponding vector field around it or, equivalently, given by the sign of the Jacobian determinant of this vector field. Thence, we even obtain two separate densities, one for each orientation.}

The same statistical problem appears in several closely related forms.
Zeros of complex random fields are phase singularities: the phase is
undefined at the zero, and loops around zeros can carry integer winding.
This viewpoint originates in the wave-dislocation theory of Nye and Berry
and was developed further in the statistics of random waves and singular
optics~\cite{NyeBerry1974_ProcRSocA_Dislocations,
BerryDennis2000_RSPA_PhaseSingularities,
DennisOHolleranPadgett2009_ProgressInOptics_SingularOptics}.
From the spectral side, isolated degeneracies and diabolical points are
governed by codimension counting and have been studied in parameter-dependent
Hamiltonians and random-matrix models~\cite{vonNeumannWigner1929_AdiabaticEigenvalues,
BerryWilkinson1984_ProcRSocA_Diabolical,
WilkinsonAustin1993_PRA_DensitiesDegeneracies,
WalkerWilkinson1995_PRL_ChernFluctuations,Wal+96,
Yarkony1996RMP}.
They also underlie geometric and adiabatic response, where large curvature is
controlled by nearby degeneracies~\cite{SteuwerSimons1998_AdiabaticCurvatureDistribution,
BerryShukla2018_GeometricPhaseCurvature,
BerryShukla2020_GeometricPhaseCurvatureStatistics}.
These works suggest that phase singularities, spectral degeneracies, and
curvature statistics are different expressions of the same local geometry in
parameter space.

For chiral Hamiltonians, the same local geometry appears as zero-energy
conical intersections with topological charge.  In class AIII,
gapped one-parameter families carry winding invariants, and parametric
Gaussian chiral random-matrix ensembles have been used to study winding-number
statistics~\cite{BraunHahnWaltnerGatGuhr2022_JPA_224011,
HahnKieburgGatGuhr2023_JMP_021901,
HahnKieburgGatGuhr2023_JMP_111902,HLGG24,THGGK26}. \MK{The work~\cite{MKMY26} even went beyond Gaussian ensembles and studied the impact of a level repulsion from the origin and the tail behaviour at infinity on the statistics, which found that the leading order of the winding number is essentially not impacted while new subleading order terms appear which Gaussian ensembles do not exhibit.}
\MK{Similar to cones and band structures whose topology \TechEdit{can only change} when two bands close the gap}, the winding number can change only when the chiral gap \MW{closes. Thus}, in 
a two-parameter space, zero-energy degeneracies
act as point defects separating topologically distinct one-parameter
families.  A one-parameter path crosses such a defect only after an
additional tuning, and at this non-generic transition point the winding
number jumps by the local charge of the defect.  Through the bulk--edge correspondence~\cite{KaneLubensky2014NatPhys}, this jump changes the number of
protected boundary modes~\cite{SchnyderRyuFurusakiLudwig2008_PRB,
RyuSchnyderFurusakiLudwig2010_NJP,
Chiu2016RMP,
TeoKane2010_PRB_TopologicalDefects}.
This motivates the computation of the mean density of these defects in a
general parameter-dependent chiral random-matrix field.

Topology is usually formulated most transparently for clean band
Hamiltonians, where Bloch momentum provides the parameter space and global
invariants can be defined from smooth eigenstates.  In chaotic or disordered
systems this structure is absent, but the symmetry class remains well defined.
This makes parametric random-matrix theory a natural framework for asking
which topological and geometric features persist beyond the clean limit.
Previous work has \MW{argued} that such models exhibit universal statistics of
Chern numbers and Berry curvature in class~A
\cite{WalkerWilkinson1995_PRL_ChernFluctuations,
GatWilkinson2021_SciPost,
SwartzbergWilkinsonGat2023_SciPost}, and winding-number statistics in
chiral ensembles
\cite{BraunHahnWaltnerGatGuhr2022_JPA_224011,
HahnKieburgGatGuhr2023_JMP_021901,
HahnKieburgGatGuhr2023_JMP_111902,HLGG24,MKMY26,THGGK26}.

Here we focus on the local singularities underlying such topological
structure: zero-energy conical intersections in a two-parameter chiral
random-matrix field.  We derive their mean density for a two-parameter centred Gaussian random-matrix \TechEdit{field} in class AIII, specified by an
arbitrary sufficiently smooth covariance kernel.
The calculation combines a Kac-Rice approach~\cite{Kac43,Rice45} with
a local coordinate transformation.  The resulting density
factorizes into  the density
for a \replaced[id=OG]{\TechEdit{uncorrelated}}{fundamental} model specified in terms of uncorrelated Ginibre matrices \MW{(as defined in \cite{Ginibre1965_JMP})}, 
a geometric factor,  and a factor 
which differs from unity only if the correlation function of the model is complex Hermitian. 
The latter factor is a function of a `Hermiticity parameter' $\epsilon$ \MK{which is a functional of the covariance kernel}.

The remainder of the \MK{present work} is organised as follows.
Section~\ref{sec:model} defines the chiral random-matrix field and the 
zero-density observable.  Section~\ref{sec: 3} uses a result obtained 
by Chalker and Mehlig  \cite{ChalkerMehlig1998,MehligChalker2000} to derive the mean density
for the \replaced[id=OG]{\TechEdit{uncorrelated}}{fundamental} model using the Kac-Rice approach. Chalker and Mehlig's results are asymptotic for $N\to \infty$
,where $N$ is matrix dimension, however extensions of their result \cite{BD20,Fyodorov2018,ATTZ2020}
show that our results are exact for all $N$.
  Section \ref{sec: 4} 
discusses how this calculation is modified to \MW{obtain the mean density $\langle n\rangle$ 
for a general correlation function. The argument also shows how the mean density of 
degeneracies for \MK{positively and negatively oriented cones}, $\langle n_+\rangle$ and 
$\langle n_-\rangle$, can be obtained.} \MK{In Section~\ref{sec:example}, we discuss the case of a homogeneous covariance kernel, meaning it is translation invariant, and}
section~\ref{sec:discussion} is \MW{our concluding summary, combined with some further 
inferences from our calculations and discussion of prospects for further work}.

\section{\label{sec:model}Model and zero-density observable}

\subsection{\label{subsec:AIII_field}AIII chiral random-matrix field}

We consider a two-parameter family of Hermitian Hamiltonians \(H(p)\) in
symmetry class AIII. The parameter space is a two-dimensional manifold
\(\mathcal M\), and we write \(p=(x,y)\) in local coordinates. Chiral
symmetry is implemented by a unitary operator, \MK{which can be written in the chiral basis as follows}
\begin{equation}
\mathcal C=
\begin{pmatrix}
\mathbb I_N & 0\\[2pt]
0 & -\mathbb I_N
\end{pmatrix},
\qquad
\{\mathcal C,H(p)\}=0,
\label{eq:chiral_symmetry}
\end{equation}
\MK{where $\{A,B\}=AB+BA$ is the anticommutator. This implies that the Hamiltonian has a block off-diagonal form in this basis}
\begin{equation}
H(p)=
\begin{pmatrix}
0 & K(p)\\
K^\dagger(p) & 0
\end{pmatrix}.
\label{eq:AIII_block_form}
\end{equation}

We model the off-diagonal block \(K(p)\) as a centered \MW{(i.e. zero-mean)} complex Gaussian
random matrix field whose covariance \MK{kernel} is isotropic in matrix space, i.e.,
\begin{eqnarray}
\begin{split}
\big\langle \New{K_{ij}^*(p)\,K_{kl}(p')}\big\rangle
&=
\frac{1}{N}\,\delta_{ik}\delta_{jl}\,c(p,p'),
\\
\big\langle K_{ij}(p)\,K_{kl}(p')\big\rangle&=0 .
\end{split}
\label{eq:K_covariance}
\end{eqnarray}
Here, \(\langle\cdot\rangle\) denotes the ensemble average \MW{and \FiniteN{$N\geq 1$} is the dimension 
of the matrix}. The scalar kernel
\(c(p,p')\) contains all dependence on the external parameters. 
For each fixed \(p\), Eq.~\eqref{eq:K_covariance} implies that
\(K(p)\) is a complex Ginibre matrix with \MK{matrix} entry variance \(c(p,p)/N\). With
this normalization, the spectrum of \(H(p)\) remains \(O(1)\) as
\(N\to\infty\) \cite{Ginibre1965_JMP}.

The covariance kernel is assumed to be sufficiently smooth and Hermitian
positive definite, \replaced[id=OG]{so that}{i.e.,}
\begin{equation}
c(p',p)=c^*(p,p') \qquad{\rm and}\qquad c(p,p)>0.
\label{eq:Hermitian_kernel}
\end{equation}
 Thus, \(c(p,p')\) may have a complex phase for
\(p\neq p'\). \MK{The model has a gauge invariance under a} local phase redefinition of the random field,
\begin{equation}
K(p)\longmapsto e^{i\phi(p)}K(p),
\label{eq:local_phase_redefinition}
\end{equation}
\MK{ which} changes the covariance kernel according to
\begin{equation}
c(p,p')\longmapsto
\New{e^{i[\phi(p')-\phi(p)]}}c(p,p') .
\label{eq:kernel_gauge_transformation}
\end{equation}
Phases of this form are pure gauge and do not change the zero set of
\(\det K(p)\). \MK{This means that locally one can bring the covariance kernel to a real symmetric kernel. Globally, this is not guaranteed since the complex phase of $c(p,p') $ is not necessarily factorising in a function in $p$ and $p'$. Therefore,} a general Hermitian kernel need not be reducible to
a real-symmetric \MK{covariance} kernel by such a phase redefinition. 

\begin{figure}
    \centering
    \includegraphics[width=1\linewidth]{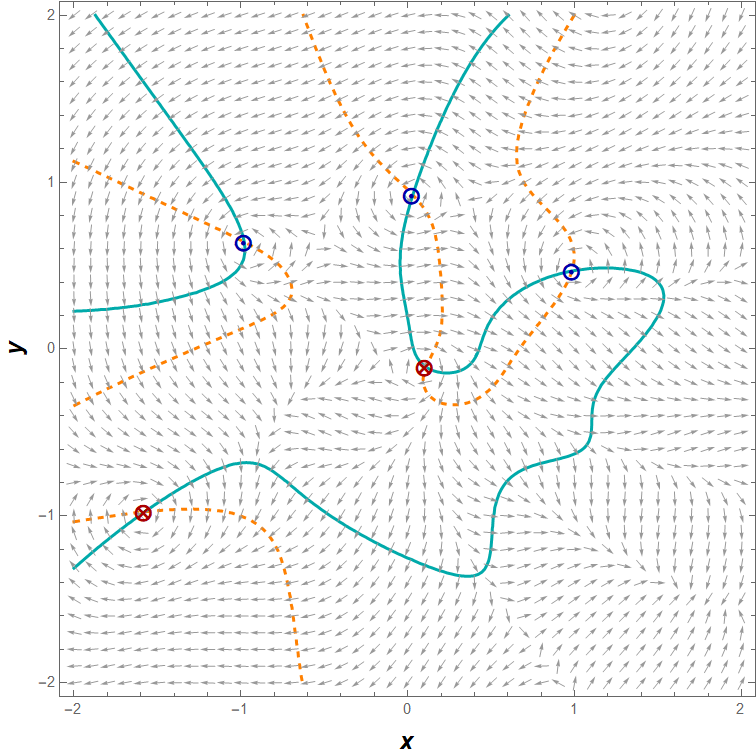}
    \caption{\TechEdit{Realization of $\det(K(x,y))$ where $K(x,y)=G_0 +G_1 x+G_2 y$ \New{and} $G_i$ are independent Ginibre matrices. $K(x,y)$ is the off-diagonal part of the Hamiltonian, as defined in equation \ref{eq:AIII_block_form}}.
    The solid \TechEdit{cyan} and dashed \TechEdit{orange} curves denote the zero sets of
    \(\operatorname{Re}\det K(p)\) and \(\operatorname{Im}\det K(p)\),
    respectively.  Their transverse intersections are the zero-energy
    positions of conical intersections  \replaced[id=OG]{whose total}{counted by theunsigned} density is \(n(p)\). \added[id=OG]{The arrows show the direction of the local winding field \New{$\nabla \arg(\det K(x,y))$ where $\nabla=(\partial_x ,\partial_y)$.}} \revision{The signs of the local winding charges are indicated schematically.}}
    \label{fig:zeros_plane}
    
\end{figure}

\subsection{\label{subsec:zero_density}Zero-energy conical intersections and \replaced[id=OG]{their}{zero} density}

In a chiral Hamiltonian, the spectrum is symmetric about zero energy.  Hence
a\replaced[id=OG]{n intersection of energy \TechEdit{bands}}{ degeneracy} at \replaced[id=OG]{zero energy}{the symmetry point} occurs exactly when the off-diagonal block
\(K(p)\) has a zero \replaced[id=OG]{eigen}{singular }value.  Equivalently, the zero-energy
degeneracies are the zeros of the complex scalar field
\begin{equation}
\det K(p)=0 .
\label{eq:zero_condition}
\end{equation}
Thus, in the AIII problem, the study of zero-energy conical intersections is
reduced to the study of the zero set of \(\det K(p)\) \MK{or, equivalently, \revision{the zeros of} the real vector field $p=(p_1,p_2)\mapsto (\operatorname{Re}\det K,\operatorname{Im}\det K)$.}

Geometrically, the zeros of \(\det K\) are the intersections of the two
level sets
\begin{equation}\label{eq:zerocurves}
\operatorname{Re}\det K=0,
\qquad
\operatorname{Im}\det K=0\ ,
\end{equation}
\replaced[id=OG]{so that the zero-crossing manifold is codimension-two, in contrast with generic crossings which are codimension-three by the Wigner--von Neumann theorem, and therefore consists of isolated points in}{ 
For} a generic two-parameter family\replaced[id=OG]{. Moreover, at a generic zero-crossing the curves \eqref{eq:zerocurves}}{\MK{we expect simple zeros so that these two types of curves}} intersect transversely,
as illustrated in Fig.~\ref{fig:zeros_plane}, \replaced[id=OG]{so that}{
Such transverse intersections
are the simple zeros of \(\det K\), and they correspond to zero-energy
conical intersections of the chiral Hamiltonian. \MK{The orientation of the cone is then the sign of}} the Jacobian determinant
\begin{equation}\label{J.def}
\begin{split}
J&=\det\left[\begin{array}{cc} \partial_1 \operatorname{Re}\det K & \partial_2 \operatorname{Re}\det K \\ \partial_1 \operatorname{Im}\det K & \partial_2 \operatorname{Im}\det K\end{array}\right]\\
&=\frac{i}{2}\det\left[\begin{array}{cc} \partial_1 \det K & \partial_2 \det K \\ \partial_1 \det K^\dagger & \partial_2 \det K^\dagger \end{array}\right]
\end{split}
\end{equation}
\replaced[id=OG]{at the crossing is nonzero}{at the zero}.

\replaced[id=OG]{Near generic zeros of $\det K$, the intersecting energy bands form a double cone, which is traversed in the positive (respectively negative) sense when $p$ is swept along a positively oriented loop around the crossing point if $J>0$ (respectively $J<0$). Crossings where $J=0$ are degenerate, either because the zero curves of \eqref{eq:zerocurves} meet tangentially, or because there is a direction along which the vanishing of $\det K$ is faster than linear. Degenerate \TechEdit{crossings} are of higher codimension, and therefore occur with zero probability in our model.} 
{At a simple zero of \(\det K\), only one \replaced[id=OG]{eigen}{singular }value of \(K\) vanishes,
and it varies linearly to first order under a transverse displacement in 
parameter space.  \MW{This is the chiral analogue} of the Wigner--von
Neumann codimension argument.  A generic degeneracy of two levels in a
Hermitian Hamiltonian has codimension three.  In the chiral problem, however,
the relevant crossing is pinned to the symmetry point, and the remaining
condition is the single complex equation \(\det K(p)=0\), namely two real
equations.  Thus zero-energy chiral degeneracies are generically isolated in
a two-dimensional parameter space.  Non-transverse intersections, or
equivalently non-simple zeros, require additional tuning, \MK{especially conditioning of the matrix field with a third real condition $J=0$}, and therefore have
higher codimension. They are not expected in a generic two-parameter family \MK{with a random field that has a probability density and no Dirac delta contributions. This is given in the considered Gaussian random matrix field.}}

The \replaced[id=OG]{\TechEdit{non-degenerate} crossings}{zeros} also have the usual AIII topological interpretation.  Along a
closed loop on which \(\det K(p)\neq 0\), the phase of \(\det K(p)\) defines
an integer winding number.  A \added[id=OG]{\TechEdit{non-degenerate} }zero of \(\det K\) is a point at which this
phase is singular, and a small loop around such a zero carries a local
winding charge \(+1\) or \(-1\), depending on the orientation of the map
\(p\mapsto\det K(p)\), \MK{meaning the sign of $J$, see~\eqref{J.def}.}  Thus zero-energy degeneracies are the local defects
through which the AIII winding number can change.  Through the bulk--edge
correspondence, such a change corresponds to a change in the number of
protected boundary modes.  In the present work, we study \MW{both the \replaced[id=OG]{total}{unsigned} 
density of these degeneracies and the density of the fraction of degeneracies with positive and negative 
winding numbers.} \MK{We notice that only the integral over the difference of the two densities is topologically invariant under continuous changes of the random field with respect to additional parameters while \revision{the integrals of the sum (the \TechEdit{total} density) and of the individual densities are not topologically invariant}.}

\MK{We denote the two random zero sets according to the orientation of the corresponding cone by
\begin{equation}
\mathcal Z_\pm
=
\bigl\{p\in\mathcal M:\det K(p)=0,\ {\rm sgn}\, J(p)=\pm1\bigr\}.
\label{eq:zero_set}
\end{equation}
For a generic configuration of a two-parameter family, \(\mathcal Z_\pm\) are discrete sets of
points.  The positive and negative densities of zero-energy conical intersections \TechEdit{are} 
\begin{equation}
n_\pm(p)=\sum_{p^{(j)}\in\mathcal Z_\pm}\delta(p-p^{(j)}).
\label{eq:pm_zero_density}
\end{equation}
Then the \replaced[id=OG]{total}{unsigned} density and the charge density \TechEdit{are}
\begin{equation}
\label{eq:unsigned_zero_density}
\begin{aligned}
\TechEdit{n(p)}&\TechEdit{{}=n_+(p)+n_-(p),}\\
\TechEdit{\rho(p)}&\TechEdit{{}=n_+(p)-n_-(p).}
\end{aligned}
\end{equation}
The total set of zeros is denoted by $\mathcal Z=\mathcal Z_+\cup\mathcal Z_-$.}

\revision{Let} $f(p)$ \revision{be} a complex-valued function of $p$ which 
has \replaced[id=OG]{non-degenerate}{simple} zeros at \MK{all zero points $p^{(j)}$} and nowhere else, \MK{whose real Jacobian determinant has the same sign as $J$ at the zero,} and which
is sufficiently differentiable in the vicinity of each \MK{$p^{(j)}$}. 
\revision{Then,}
\begin{equation}
\label{eq: 2.1}
\delta^{(2)}(f(p))=\frac{\sum_{p^{(j)}\in\mathcal Z} \delta(p-p^{(j)})}{\vert {\rm det}\,{\cal J}(p)\vert} ,
\end{equation}
where
\begin{equation}
\delta^{(2)}(f)
=
\delta(\operatorname{Re} f)\,
\delta(\operatorname{Im} f).
\label{eq:complex_delta_def}
\end{equation}
and \MK{the Jacobian}
\begin{equation}
\label{eq: 2.2}
{\cal J}(p)=
\begin{pmatrix}
\partial_{1}\operatorname{Re} f(p) &
\partial_{2}\operatorname{Re} f(p) \\
\partial_{1}\operatorname{Im} f(p) &
\partial_{2}\operatorname{Im} f(p)
\end{pmatrix}
\ .
\end{equation}
\TechEdit{We have the positive and negative densities
\begin{equation}
\label{eq: 2.3c}
\langle n_\pm(p)\rangle=\langle \delta^{(2)}(f(p))|{\rm det}\,{\cal J}(p)|\Theta[\pm \det\,{\cal J}(p)]\rangle
\end{equation}
with $\Theta$ the Heaviside step function.} \New{When integrating $n_\pm(p)$ over a certain region in the parameter space, the step function gives us the charge filter, and we count the zeros with the desired sign.}
Therefore, the expectation value of the \MK{\replaced[id=OG]{total}{unsigned} density is then
\begin{equation}
\label{eq: 2.3}
\langle n(p)\rangle=\langle n_+(p)+n_-(p)\rangle=\langle \delta^{(2)}(f(p))\vert {\rm det}\,{\cal J}(p)\vert\rangle
\end{equation}
and the one of the charge density is equal to
\begin{equation}
\label{eq: 2.3b}
\langle\rho(p)\rangle=\langle n_+(p)-n_-(p)\rangle=\langle \delta^{(2)}(f(p)){\rm det}\,{\cal J}(p)\rangle.
\end{equation}
 
}

\MK{The obvious and naive choice is} $f(p)={\rm det}\,K(p)$, but the following choice simplifies the 
calculation,
\begin{equation}
\label{eq: 2.4}
f(p)=\lambda_{\rm min}(p),
\end{equation}
where $\lambda_{\rm min}$ is the eigenvalue of $K(p)$ which is smallest in magnitude. \TechEdit{Since the determinant is equal to the product of the eigenvalues, the zero of the smallest eigenvalue is at the same point as the zero of the determinant.} \MK{Certainly, ${\rm det}\,K(p)$ has a \replaced[id=OG]{non-degenerate}{simple} zero at a point $p^{(j)}$ if and only if $\lambda_{\rm min}(p)$ has one at the very same point. Also the winding of both \replaced[id=OG]{complex functions}{vector fields around a vertex} is the same because $\partial_j {\rm det}\,K={\rm det}\,K\,\lambda_{\rm min}^{-1}\partial_j \lambda_{\rm min}$ at a \replaced[id=OG]{non-degenerate}{simple} zero, where $\lambda_{\min}\New{\rightarrow} 0$, and \revision{the Jacobian determinant is given by Eq.}~\eqref{J.def}.}

We are interested in the ensemble average of
Eq.~\eqref{eq: 2.3}, which will be evaluated using Eq.~\eqref{eq: 2.4} as our choice for $f(p)$.  
Since this expression is local, its evaluation at a point \(p\) involves only the joint Gaussian
statistics of the three matri\replaced[id=OG]{ces}{x fields}
\begin{equation}
\label{eq: 2.5}
K(p),\qquad \partial_1K(p),\qquad \partial_2K(p)
\end{equation}
which are \replaced[id=OG]{in general}{very likely} correlated, see~\eqref{eq: 2.6}. \deleted[id=OG]{\MK{As long as one is interested only in the one-point statistics,} the calculations, 
which depend upon the application of results from random matrix theory,
can be explained by \MK{tracing back the model to an uncorrelated three-matrix model where~\eqref{eq: 2.5} is a linear combination of these three Ginibre matrices which are normalised in a convenient manner. As the whole calculation is local at a single zero, a change of basis can bring the general model to random matrix field with uncorrelated matrices~\eqref{eq: 2.5} at the zero $p=0$ (one can always shift it to zero) which will be studied in Section~\ref{sec: 3}.} }

\deleted[id=OG]{The average densities~\eqref{eq: 2.3c} for the general case, where the elements of~\eqref{eq: 2.5} are correlated will then be considered 
in Section~\ref{sec: 4}. In order to facilitate discussion of these cases \MK{and relate them}, w}\added[id=OG]{W}e define a correlation coefficient between 
two complex square matrices 
\begin{equation}
\label{eq: 2.6}
    (A,B)
    =
    \frac{1}{N}
    \bigl\langle \Tr(A^\dagger B)\bigr\rangle ,
\end{equation}
\MK{which is an inner product.} \New{With the convention in Eq.~\eqref{eq:K_covariance}, we have $c(u,v)=(K(u),K(v))$.}
The correlation matrix of the elements of the vector \((K(p),\partial_1K(p),\partial_2K(p))\) \MK{with respect to this inner product is the covariance Gram matrix}
\begin{equation}
\label{eq: 2.7}
\replaced[id=OG]{C}{G}(p)=
\left.
\begin{pmatrix}
c(u,v) &
\partial_{v_1}c(u,v) &
\partial_{v_2}c(u,v)
\\[1mm]
\partial_{u_1}c(u,v) &
\partial_{u_1}\partial_{v_1}c(u,v) &
\partial_{u_1}\partial_{v_2}c(u,v)
\\[1mm]
\partial_{u_2}c(u,v) &
\partial_{u_2}\partial_{v_1}c(u,v) &
\partial_{u_2}\partial_{v_2}c(u,v)
\end{pmatrix}
\right|_{u=v=p}
\ .
\end{equation}
For a \added[id=OG]{positive} Hermitian covariance kernel $c(u,v)$, the matrix \(\TechEdit{C}(p)\) is \deleted[id=OG]{Hermitian.  For a
non-degenerate local field it is also }positive definite.

\added[id=OG]{In the next section we calculate the mean densities for the uncorrelated model where the three matrices in \eqref{eq: 2.5} are independent and identically distributed, so that the matrix $\replaced[id=OG]{C}{G}$ is proportional to the identity matrix.}
In Section~\ref{sec: 4} we show that
the \added[id=OG]{mean} densities in the general case \TechEdit{are} obtained by multiplying
\TechEdit{those} of the \MK{uncorrelated model\deleted[id=OG]{, discussed in the next section,}} by a factor \MK{depending on $\replaced[id=OG]{C}{G}(p)$}. \MK{In particular,} we find that, when $c(p,p')$ is real-valued, 
this factor is simply a geometrical construct, representing the Jacobian of a  
change of variables which reduces the general model to the \replaced[id=OG]{uncorrelated}{canonical} form.
If $c(p,p')$ is complex \replaced[id=OG]{Hermitian}{Hermitean}, however, there \MK{will be} an additional \replaced[id=OG]{factor}{\MK{term}} 
in the expression for the \MK{densities}.

\section{Evaluation of densities for the uncorrelated model}
\label{sec: 3}

\MK{\revision{As previously discussed,} we first study a case of a single point, which we set to $p=0$ without loss of generality, and where the three matrices~\eqref{eq: 2.5} at $p=0$ are statistically independent. This can be realised by drawing three statistically independent complex  
matrices $G_0=K(0),G_1=\partial_1 K(0),G_2=\partial_2 K(0)$ from the Ginibre ensemble so that
\begin{equation}
\label{eq: 3.1}
K(p)= G_0+p_1 G_1 +p_2 G_2\TechEdit{.}
\end{equation}
The matrices $G_j$ can be normalised so that
\begin{equation}
\label{eq: 3.2}
\langle \New{[G_i]^\ast_{kl}[G_j]_{k'l'}}\rangle=\frac{1}{N}\delta_{kk'}\delta_{ll'}\MW{\delta_{ij}}\ .
\end{equation}
\deleted[id=OG]{where \MW{the dimension $N\gg 1$}. }This \added[id=OG]{choice }corresponds to the covariance function \revision{$c(p,q)=1+p_1q_1+p_2q_2$}.}

\MK{We aim to evaluate the densities~\eqref{eq: 2.3c} using~\eqref{eq: 2.4}. We denote the two partial
derivatives of the smallest eigenvalue by
\begin{equation}
\label{eq: 3.3}
z_j=\partial_j \lambda_{\rm min}
\end{equation}}
\MK{so that the Jacobian determinant is
\begin{equation}
\begin{split}
\label{eq: 3.4} 
\det\,{\cal J}(p)=
\revision{\det}\begin{pmatrix}
{\rm Re}\,z_1 &
{\rm Re}\,z_2 \\
{\rm Im}\,z_1&
{\rm Im}\,z_2
\end{pmatrix}={\rm Im}(z_1^\ast z_2) 
\end{split}
\end{equation}}
and the average densities are
\begin{equation}
\label{eq: 3.5}
\langle n_\pm(0)\rangle=\langle \delta^{(2)}(\lambda_{\rm min})|{\rm Im}(z_1^\ast z_2)|\Theta(\pm{\rm Im}(z_1^\ast z_2))\rangle.
\end{equation}
The coefficients $z_j$ may be  determined by first-order perturbation theory.

\MK{
Writing $|\phi_{\rm L}\rangle=|\phi_{\rm L}(0)\rangle $, $\added[id=OG]{|\phi_{\rm R}\rangle=}|\phi_{\rm R}(0)\rangle$ for the left- and right-eigenvectors of $G_0$ with eigenvalue 
$\lambda_{\min}(0)$. Here, we use Dirac notation for inner products, by giving consideration to context, 
this should not cause confusion with the 
use of angular brackets for expectation values. Then, it is clear that
\begin{equation}
\langle\phi_{\rm L}(p)|G_0-\lambda_{\min}(0)\mathbf{I}|\phi_{\rm R}(p)\rangle=o(||p||),
\end{equation}
meaning it vanishes faster than the linear term in $p$,
as either $\langle\phi_{\rm L}(0)|[G_0-\lambda_{\min}(0)\mathbf{I}]=0$ or $[G_0-\lambda_{\min}(0)\mathbf{I}]|\phi_{\rm R}(0)\rangle=0$ when expanding to the linear order in $p$. Here, $\mathbf{I}$ is the identity matrix. \revision{Hence,}
\begin{equation}
\begin{split}
\lambda_{\min}(p)&=\frac{\langle\phi_{\rm L}(p)|K(p)|\phi_{\rm R}(p)\rangle}{\langle\phi_{\rm L}(p)|\phi_{\rm R}(p)\rangle}\\
&=\lambda_{\min}(0)+\sum_{j=1}^2p_j\frac{\langle \phi_{\rm L}(0)|G_j|\phi_{\rm R}(0)\rangle}{\langle \phi_{\rm L}(0)|\phi_{\rm R}(0)\rangle}+o(||p||),
\end{split}
\end{equation}
which results in the derivatives
\begin{equation}
\label{eq: 3.6}
z_j=\partial_j \lambda_{\rm min}
=\frac{\langle \phi_{\rm L}|G_j|\phi_{\rm R}\rangle}{\langle \phi_{\rm L}|\phi_{\rm R}\rangle},
\end{equation}
where we suppressed the argument as $p=0$. 

\revision{\replaced[id=OG]{We next study}{Further progress requires} the statistics of the $z_j$.}}
\MK{In the first step, we may} normalise eigenvectors, $\langle \phi_{\rm L}|\phi_{\rm L}\rangle=\langle \phi_{\rm R}|\phi_{\rm R}\rangle=1$.  \MK{Then, the vectors $|\phi_{\rm L}\rangle$ and $|\phi_{\rm R}(0)\rangle$ can be understood as the first column vectors of two unitary matrices $U_{\rm L}$ and $U_{\rm R}$. Additionally, these vectors are statistically independent from $G_1$ and $G_2$ as they are eigenvectors of $G_0$ which is independent of these two matrices. Thus,} the numerators $\langle \phi_{\rm L}|G_j|\phi_{\rm R}\rangle$ in \eqref{eq: 3.6} have the same 
statistics as the Ginibre matrix elements because of the two-sided unitary invariance of the 
Ginibre ensemble~\cite{Ginibre1965_JMP} \MK{which allows to absorb the two matrices $U_{\rm L}$ and $U_{\rm R}$. Therefore, \revision{\TechEdit{in distribution,}}\deleted[id=OG]{ the same as the identification}
\begin{equation}
\label{eq: 3.7}
z_j=\frac{Z_j}{\langle \phi_{\rm L}|\phi_{\rm R} \rangle},
\end{equation}
where $Z_j$ are independent Gaussian complex variables with variance $\langle|Z_i|^2\rangle=1/N$ by~\eqref{eq: 3.2} and isotropically distributed in the Argand plane and statistically independent of $\langle \phi_{\rm L}|\phi_{\rm R} \rangle$.}

Equation \eqref{eq: 3.7} shows that we require information about the eigenvector overlaps 
$\langle \phi_{\rm L}|\phi_{\rm R} \rangle$ to make further progress. These were investigated 
by Chalker and Mehlig~\cite{ChalkerMehlig1998}\MK{, who employed the normalisation $\langle \widetilde{\phi}_{\rm L,\alpha}|\widetilde{\phi}_{\rm R,\beta} \rangle=\delta_{\alpha\beta}$ for the eigenvectors. The relation to our normalisation is $\langle \widetilde{\phi}_{\rm L,\alpha}|\widetilde{\phi}_{\rm L,\alpha} \rangle\langle \widetilde{\phi}_{\rm R,\alpha}|\widetilde{\phi}_{\rm R,\alpha} \rangle=1/|\langle \phi_{{\rm L,\alpha}}|\phi_{{\rm R},\alpha}\rangle |^2$.} Converting their equation (5) to our normalisation, 
they show that\MW{, asymptotically as $N\to \infty$}\FiniteN{ for $|\lambda|<1$}, 
\begin{equation}
\label{eq: 3.8}
\frac{1}{N}\bigg\langle \sum_\alpha \MK{\delta^{(2)}}(\lambda-\lambda_\alpha) 
\frac{1}{|\langle \phi_{{\rm L},\alpha}|\phi_{{\rm R},\alpha}\rangle |^2}\bigg\rangle 
\MW{\sim}\frac{N}{\pi}\left(1-|\lambda|^2\right),
\end{equation}
where $|\phi_{{\rm L},\alpha}\rangle$ and $|\phi_{{\rm R},\alpha}\rangle$ are 
the left- and right-eigenvectors with eigenvalue $\lambda_\alpha$.
For our purposes, \MK{we only require the} information about the eigenvalue with smallest magnitude \replaced[id=OG]{$\lambda_{\rm min}=0$}{$\lambda\to0$}.
\FiniteN{Indeed, at $\lambda=0$, Eq.~\eqref{eq: 3.8} holds as an equality for every $N\geq 1$~\cite{Fyodorov2018,ATTZ2020,BD20}, so that}
\begin{equation}
\label{eq: 3.9}
\frac{1}{N}\bigg\langle \MK{\delta^{(2)}}(\lambda_{\rm min}) \frac{1}{|\langle \phi_{\rm L}|\phi_{\rm R}\rangle |^2}\bigg\rangle 
\FiniteNeq\frac{N}{\pi}
\ .
\end{equation}

\MK{Employing the independence of the quantities $Z_j$ in~\eqref{eq: 3.7}} of the overlaps $\langle \phi_{\rm L}| \phi_{\rm R}\rangle$, \MK{we arrive at
\begin{equation}
\label{eq: 3.10}
\begin{split}
\langle n_\pm(0)\rangle=&\bigg\langle 
\frac{\delta^{(2)}(\lambda_{\rm min}) }{|\langle \phi_{\rm L}|\phi_{\rm R}\rangle |^2}\bigg\rangle\langle |{\rm Im}(Z_1^\ast Z_2)|\Theta(\pm{\rm Im}(Z_1^\ast Z_2))\rangle
 \\
\FiniteNeq&\frac{N^2}{2\pi}\langle |{\rm Im}(Z_1^\ast Z_2)|\rangle\ ,
\end{split}
\end{equation}
\replaced[id=OG]{where in the last step we used the fact the Gaussian distribution is invariant under sign flip.}{We could drop the Heaviside step function at the expense of multiplying with $1/2$ as centred Gaussian random variables are reflection invariant about the origin.}}

The average over $Z_1$ and $Z_2$ can be performed by standard \TechEdit{techniques. It is}
\begin{equation}
\label{eq: 3.11}
\langle |{\rm Im}(Z_1^\ast Z_2)|\rangle=\MK{\frac{1}{2N}}
.
\end{equation}
A generalisation of this result will be derived in section~\ref{sec: 4}.

The \MK{averaged densities for the uncorrelated model \TechEdit{are}, therefore,
\begin{equation}
\label{eq: 3.12}
\langle n(0)\rangle=2\langle n_\pm(0)\rangle\FiniteNeq \frac{N}{2\pi}\ ;
\end{equation}}
\added[id=OG]{note that this \FiniteN{expression is exact for every $N\geq 1$}.} \MK{We underline that the relation between $\langle n(0)\rangle$ and $\langle n_\pm(0)\rangle$ is only so simple in this case as the simple model~\eqref{eq: 3.1} does not prefer any orientation of the cones. This will be different for general covariance kernel, see the next section.}

\section{Densities for a general covariance kernel}
\label{sec: 4}

\MK{In section~\ref{sec: 3}, we obtained an expression for the \replaced[id=OG]{mean}{averaged} densities~\eqref{eq: 2.3c} and~\eqref{eq: 2.3} when the \deleted[id=OG]{model gives uncorrelated }matrices~\eqref{eq: 2.5} \added[id=OG]{are uncorrelated} at the zero. \replaced[id=OG]{We turn next to the general case where}{In general} this is not the case\deleted[id=OG]{ and we have to circumvent this problem}. For this \replaced[id=OG]{purpose}{reason} we first rewrite the densities as follows
\begin{equation}
\label{eq: 4.1}
\langle n_\pm(p)\rangle=
\bigg\langle \delta^{(2)}(\lambda_{\rm min})
\frac{|{\rm det}\,j|}{|\langle \phi_{\rm L}|\phi_{\rm R}\rangle|^2}
\Theta(\pm{\rm det}\,j)\bigg\rangle,
\end{equation}}
\MW{where we define another $2\times 2$ matrix}
\begin{equation}
\label{eq: 4.2}
\MW{
j\equiv\begin{pmatrix}
{\rm Re}\, \langle \phi_{\rm L}|\partial_1 K|\phi_{\rm R}\rangle&
{\rm Re}\, \langle \phi_{\rm L}|\partial_2 K|\phi_{\rm R}\rangle \\
{\rm Im}\, \langle \phi_{\rm L}|\partial_1 K|\phi_{\rm R}\rangle&
{\rm Im}\, \langle \phi_{\rm L}|\partial_2 K|\phi_{\rm R}\rangle
\end{pmatrix}
\ .
}
\end{equation}
\MK{The question is how to go forward as $j$ is \deleted[id=OG]{at the moment }not statistically independent \replaced[id=OG]{of}{to} $|\langle \phi_{\rm L}|\phi_{\rm R}\rangle|^2$.}

\subsection{Decoupling the matrices}\label{sec:decouple}

\revision{\TechEdit{First,} we define the \replaced[id=OG]{auxiliary}{modified} matrix fields}
\begin{equation}
\label{eq: 4.3}
\tilde G_l=\partial_l K-\alpha_l K\ {\rm with}\  \alpha_l=\New{\frac{(K,\partial_l K)}{(K,K)}=\frac{{C}_{0l}}{{C}_{00}}}\ ,
\end{equation}
\added[id=OG]{using a numbering of the rows and columns of the correlation matrix ${C}$ that starts from 0.} 

In this way, $K$ becomes uncorrelated \replaced[id=OG]{with}{to} $\TechEdit{\tilde G_1}$ and $\TechEdit{\tilde G_2}$ at any fixed point $p$ and hence at every zero of $\lambda_{\min}$. However, there is still a remaining correlation between $\TechEdit{\tilde G_1}$ and $\TechEdit{\tilde G_2}$\deleted[id=OG]{ which is the origin of $\langle n_+(p)\rangle\neq \langle n_-(p)\rangle$ in general}, namely
\begin{equation}
\langle \New{[\tilde G_i]^\ast_{kl}[\tilde G_j]_{k'l'}}\rangle=\New{\frac{\replaced[id=OG]{\tilde C_{ij}}{(G_i,G_j)}}{N}}\delta_{kk'}\delta_{ll'}
\end{equation}
with

\added[id=OG]{
\begin{equation}\label{a.def}
\begin{split}
\tilde C_{ij}&=(\tilde G_i, \tilde G_j)=C_{ij}-\frac{{C}_{i0}C_{0j}}{{C}_{00}}\\
&=c(p,p)\partial_{p_j}\partial_{q_{\TechEdit{i}}}{\rm log}\,c(q,p)|_{q=p}
\end{split}
\end{equation}
}

\TechEdit{using} the inner product~\eqref{eq: 2.6}\replaced[id=OG]{ and}{. To derive this one needs} the Hermiticity $c(q,p)=c^*(p,q)$\deleted[id=OG]{ implying $\partial_{q_j}c(q,p)|_{q=p}=\partial_{p_j}c^*(q,p)|_{q=p}$}.
\replaced[id=OG]{Since}{Because} the matrices $K$ and \MK{$\TechEdit{\tilde G_j}$} are centred Gaussian variables, 
their lack of correlation implies that they are independent.

\MK{\deleted[id=OG]{We can replace $\partial_l K$ by $G_l$ in the matrix~\eqref{eq: 4.2} since }For $\lambda_{\min}=0$, as conditioned by the Dirac delta function in~\eqref{eq: 4.1}, \added[id=OG]{we can replace $\partial_l K$ by $\TechEdit{\tilde G_l}$ in the matrix~\eqref{eq: 4.2} since }\deleted[id=OG]{it is}
\begin{align}
\langle \phi_{\rm L}|\partial_l K|\phi_{\rm R}\rangle|_{\lambda_{\min}=0}&=[\langle \phi_{\rm L}|\TechEdit{\tilde G_l}|\phi_{\rm R}\rangle+\alpha_l\langle \phi_{\rm L}|K|\phi_{\rm R}\rangle]_{\lambda_{\min}=0}\nonumber\\
&=\langle \phi_{\rm L}|\TechEdit{\tilde G_l}|\phi_{\rm R}\rangle|_{\lambda_{\min}=0},
\end{align}
where we recall that \deleted[id=OG]{$|\phi_{\rm R}\rangle$ is the eigenvector of $K$ to $\lambda_{\min}$, i.e., }$K|\phi_{\rm R}\rangle=\lambda_{\min}|\phi_{\rm R}\rangle$. 

\replaced[id=OG]{Furthermore}{Additionally}, the \added[id=OG]{joint distribution} of the pair $\tilde G_1, \tilde G_2$ \TechEdit{satisfies} a bi-unitary invariance \added[id=OG]{under the transformation }$(\tilde G_1, \tilde G_2)\to(U_{\rm L} \tilde G_1U_{\rm R}^\dagger,U_{\rm L} \tilde G_2U_{\rm R}^\dagger)$ like in the uncorrelated case, so that \replaced[id=OG]{their matrix elements can be calculated in a fixed basis,}{the left and right eigenvectors for $\lambda_{\min}$ can be absorbed} which tells us that $\tilde Z_l=\langle \phi_{\rm L}| \tilde G_l|\phi_{\rm R}\rangle$ are statistically independent of $K$ and, thus, of $\lambda_{\rm min}$ and $|\langle \phi_{\rm L}|\phi_{\rm R}\rangle |^2$. This allows us to write
\begin{equation}
\label{eq: 4.6}
\langle n_\pm(p)\rangle=
\bigg\langle 
\frac{\delta^{(2)}(\lambda_{\rm min})}{|\langle \phi_{\rm L}|\phi_{\rm R}\rangle|^2}
\bigg\rangle\bigg\langle |{\rm Im}(\tilde Z_1^* \tilde Z_2)|
\Theta(\pm{\rm Im}(\tilde Z_1^* \tilde Z_2))\bigg\rangle
\end{equation}
\replaced[id=OG]{since}{as} ${\rm det}\,j|_{\lambda_{\min}=0}={\rm Im}(\TechEdit{\tilde Z_1}^*\TechEdit{\tilde Z_2})$, which is the counterpart of~\eqref{eq: 3.10}\deleted[id=OG]{ where the difference is implicit in the correlation}. Let us emphasize anew that this factorization is highly non-trivial and comes more like a surprise.}

\MK{\revision{The first \replaced[id=OG]{factor}{term} in Eq.~\eqref{eq: 4.6} acquires an additional factor $1/c(p,p)$, because $K(p)$ has entry variance $c(p,p)/N$. The second term, however, differs from the uncorrelated case and requires an analysis of the Hermitian $2\times2$ covariance matrix ${\tilde C}\deleted[id=OG]{=\{a_{lk}\}_{l,k=1,2}}$, \added[id=OG]{whose elements are $\tilde C_{lk}$, $l,k=1,2$.}} Therefore, we arrive at
\begin{equation}
\label{eq: 4.9}
\langle n_\pm(p)\rangle\FiniteNeq\frac{N^2}{c(p,p)\pi}
\langle \vert{\rm Im}(\TechEdit{\tilde Z_1}^\ast \TechEdit{\tilde Z_2})\vert\Theta(\pm{\rm Im}(\TechEdit{\tilde Z_1}^\ast \TechEdit{\tilde Z_2}))\rangle.
\end{equation}
}

\subsection{Calculating the remaining expectation value}
\label{sec:correlation}

What remains to be calculated is the expectation value over the Gaussian random vector $\New{\tilde Z}=(\New{\tilde Z_1},\New{\tilde Z_2})^T\in\mathbb{C}^2$\TechEdit{,} which \TechEdit{follows the joint distribution of} the $(1,1)$ components of $\TechEdit{\tilde G_1}$ and $\TechEdit{\tilde G_2}$\TechEdit{, and} whose probability density is \revision{the Gaussian probability density function}
\begin{align}
P(\New{\tilde Z})&=\frac{N^2}{\pi^2\det \tilde C}\exp\left[-N\New{\tilde Z}^\dagger \revision{(\tilde C^T)^{-1}}\New{\tilde Z}\right]\\
&=\frac{N^2}{\pi^2\det \tilde C}\exp\left[-\frac{N}{\det \tilde C}\New{\tilde Z}^\dagger R\New{\tilde Z}\revision{+}\frac{N\,{\rm Im}\,\tilde C_{12}}{\revision{\det \tilde C}}\New{\tilde Z}^\dagger \tau_2 \New{\tilde Z}\right].\nonumber
\end{align}
\New{The transpose in the Gaussian density follows from $\langle\tilde Z_i^*\tilde Z_j\rangle=\tilde C_{ij}/N$, so that $\langle\tilde Z\tilde Z^\dagger\rangle=\tilde C^T/N$.}
\revision{Here $d^2\New{\tilde Z_j}=d(\operatorname{Re}\New{\tilde Z_j})\,d(\operatorname{Im}\New{\tilde Z_j})$, so the integration measure on $\mathbb C^2$ is $d^2\New{\tilde Z_1}\,d^2\New{\tilde Z_2}$, $\tau_2$ denotes the second Pauli matrix, and} 
\begin{equation}\label{eq:R}
R=\left[\begin{array}{cc} \tilde C_{22} & -{\rm Re}\, \tilde C_{12} \\ -{\rm Re}\, \tilde C_{12} & \tilde C_{11}\end{array}\right]=R^T.
\end{equation}
We have used that \revision{$\det \tilde C\,(\tilde C^T)^{-1}=R-{\rm Im}\,\tilde C_{12}\tau_2$} and that $\tilde C=\tilde C^\dagger$\deleted[id=OG]{ is Hermitian}. The matrix $R$ is real symmetric and positive definite. Hence, there is a \deleted[id=OG]{positive definite upper triangular }real matrix $T$ such that $R=T^TT$ \New{and $\det T>0$}. 

\added[id=OG]{To calculate
\begin{multline}
\langle \vert{\rm Im}(\New{\tilde Z_1}^\ast \New{\tilde Z_2})\vert\Theta(\pm{\rm Im}(\New{\tilde Z_1}^\ast \New{\tilde Z_2}))\rangle\\
=\int \vert{\rm Im}(\New{\tilde Z_1}^\ast \New{\tilde Z_2})\vert\Theta(\pm{\rm Im}(\New{\tilde Z_1}^\ast \New{\tilde Z_2}))\,\TechEdit{P(\New{\tilde Z})}\,d^2\New{\tilde Z_1}\,d^2\New{\tilde Z_2}
\end{multline}}
\deleted[id=OG]{Furthermore, }we can write
\begin{equation}
{\rm Im}(\TechEdit{\New{\tilde Z_1}}^* \TechEdit{\New{\tilde Z_2}})=\frac{1}{2} \TechEdit{\New{\tilde Z}}^\dagger \tau_2 \TechEdit{\New{\tilde Z}}.
\end{equation}
\revision{It is helpful to substitute}
\begin{equation}
\New{\tilde Z=\sqrt{\det \tilde C/N}\,T^{-1}Z}\ ,
\end{equation}
\replaced[id=OG]{and make use of}{since for any $2\times 2$ matrix $X$ there is} the \added[id=OG]{cofactor} identity $\tau_2X=\det(X)(X^T)^{-1}\tau_2$ \replaced[id=OG]{that holds for any $2\times 2$ matrix $X$}{due to the simple relation to the cofactor matrix}. \replaced[id=OG]{Under this change of variable}{\revision{Thus,}}
\begin{equation}
\TechEdit{\New{\tilde Z}}^\dagger \tau_2 \TechEdit{\New{\tilde Z}}
\New{=}
\frac{\det \tilde C}{N}\New{Z}^\dagger (T^T)^{-1}\tau_2T^{-1}\New{Z}
=\frac{\det \tilde C}{N\det T}\New{Z}^\dagger\tau_2\New{Z}\ ,
\end{equation}
and 
\begin{equation}
d^2 \TechEdit{\New{\tilde Z_1}}d^2 \TechEdit{\New{\tilde Z_2}}
\mapsto (\det \tilde C/N\det T)^{2}d^2\New{Z_1}d^2\New{Z_2}\ .
\end{equation}
\deleted[id=OG]{. Here, we can employ $\det T=\sqrt{\det R}$}Collecting everything we obtain\added[id=OG]{, using $\det T=\sqrt{\det R}$,}
\begin{equation}\label{calc1}
\begin{split}
&\langle \vert{\rm Im}(\TechEdit{\New{\tilde Z_1}}^\ast \TechEdit{\New{\tilde Z_2}})\vert\Theta(\pm{\rm Im}(\TechEdit{\New{\tilde Z_1}}^\ast \TechEdit{\New{\tilde Z_2}}))\rangle\\
&\quad=\frac{\det \tilde C^2}{2\pi^2N\det R^{3/2}}\int_{\mathbb{C}^2}\vert\New{Z}^\dagger\tau_2\New{Z}\vert\Theta(\pm\New{Z}^\dagger\tau_2\New{Z})\\
& \quad\times \exp\left[-\New{Z}^\dagger \New{Z}\revision{+}\epsilon\New{Z}^\dagger\tau_2\New{Z}\right]d^2\New{Z_1}d^2\New{Z_2}
\end{split}
\end{equation}
with

\begin{equation}
\label{eq: 5.9}
\epsilon=\frac{\,{\rm Im}\,\tilde C_{12}}{\sqrt{\det R}}=\frac{{\rm Im}\,\tilde C_{12}}{\sqrt{\tilde C_{11}\tilde C_{22}-({\rm Re}\,\tilde C_{12})^2}}\in(-1,1).
\end{equation}
The bound \replaced[id=OG]{on}{of} $\epsilon$ follows from the fact that $\det \tilde C>0$.

\revision{
We diagonalise the second Pauli matrix as
$\tau_2=U\tau_3U^\dagger$, where $U$ is unitary and
$\tau_3$ is the third Pauli matrix.
We then make the change of integration variables
$\New{Z}\mapsto U\New{Z}$,
retaining the same notation for the new variables.
Since $U$ is unitary, the integration measure is unchanged,
and the quadratic form becomes
$\New{Z}^\dagger\tau_3\New{Z}
=|\New{Z_1}|^2-|\New{Z_2}|^2$.
}

\begin{equation}
\begin{split}
&\int_{\mathbb{C}^2}\vert\New{Z}^\dagger\tau_2\New{Z}\vert\Theta(\pm\New{Z}^\dagger\tau_2\New{Z}) e^{-\New{Z}^\dagger \New{Z}\revision{+}\epsilon\New{Z}^\dagger\tau_2\New{Z}}\frac{d^2\New{Z_1}d^2\New{Z_2}}{\pi^2}\\
=&\int_{\mathbb{C}^2}\vert\,|\New{Z_1}|^2-|\New{Z_2}|^2\vert\Theta(\pm|\New{Z_1}|^2\mp|\New{Z_2}|^2)\\
&\times \exp\left[-(1\revision{-}\epsilon)|\New{Z_1}|^2-(1\revision{+}\epsilon)|\New{Z_2}|^2\right]\frac{d^2\New{Z_1}d^2\New{Z_2}}{\pi^2}.
\end{split}
\end{equation}
When going over to polar coordinates $\New{Z_l}=\sqrt{R_l}e^{i\varphi_l}$, for $l=1,2$,\deleted[id=OG]{ with squared radii} the integral simplifies drastically to
\begin{equation}
\begin{split}
&\int_{\mathbb{C}^2}\vert\New{Z}^\dagger\New{\tau_3}\New{Z}\vert\Theta(\pm\New{Z}^\dagger\New{\tau_3}\New{Z}) e^{-\New{Z}^\dagger \New{Z}\revision{+}\epsilon\New{Z}^\dagger\New{\tau_3}\New{Z}}\frac{d^2\New{Z_1}d^2\New{Z_2}}{\pi^2}=\\
&\int_{\mathbb{R}_+^2}\vert\,R_1-R_2\vert\Theta(\pm R_1\mp R_2) e^{-(1\revision{-}\epsilon)R_1-(1\revision{+}\epsilon)R_2}dR_1dR_2\ .
\end{split}
\end{equation}
\revision{To evaluate the two orientations, we make a separate change of variables in each domain selected by the Heaviside function. Set $S=(R_1+R_2)/2$ and $r=\pm(R_1-R_2)$, with the upper (lower) sign for the positive (negative) orientation. Thus $R_1=S\pm r/2$ and $R_2=S\mp r/2$. The Jacobian has absolute value one, $\left|\det\frac{\partial(R_1,R_2)}{\partial(S,r)}\right|=1$. The constraints $R_1,R_2\geq0$ and $\Theta(\pm(R_1-R_2))$ become $S\geq0$ and $0\leq r\leq2S$. Moreover, the exponent becomes $-2S\pm\epsilon r$ and $|R_1-R_2|=r$. Consequently, the integral becomes}
\begin{equation}\label{calc2}
\begin{split}
&\int_{\mathbb{R}_+^2}\vert\,R_1-R_2\vert\Theta(\pm R_1\mp R_2) e^{-(1\revision{-}\epsilon)R_1-(1\revision{+}\epsilon)R_2}dR_1dR_2\\
&=\int_{\mathbb{R}_+}dS\int_{0}^{2S}dr\,r  e^{-2S\pm\epsilon r}=\frac{1}{2(1\mp\epsilon)^2}.
\end{split}
\end{equation}
The factor $1/(1\mp\epsilon)$ can be \replaced[id=OG]{rewritten}{massaged a bit} as follows
\begin{equation}
\frac{1}{1\mp\epsilon}=\frac{1\pm\epsilon}{1-\epsilon^2}=\frac{\det R}{\det \tilde C}(1\pm\epsilon).
\end{equation}
We plug this into~\eqref{calc2}, then into~\eqref{calc1} and finally into~\eqref{eq: 4.9} to arrive at the result
\begin{equation}
\label{npm.result}
\begin{split}
\langle n_\pm(p)\rangle&\FiniteNeq\frac{N\sqrt{\det R}}{4\pi c(p,p)}(1\pm\epsilon)^2\\
&=\frac{N[\sqrt{\tilde C_{11}\tilde C_{22}-({\rm Re}\,\tilde C_{12})^2}\pm{\rm Im}\,\tilde C_{12}]^2}{4\pi c(p,p)\sqrt{\tilde C_{11}\tilde C_{22}-({\rm Re}\,\tilde C_{12})^2}}
\end{split}
\end{equation}
\deleted[id=OG]{where $\tilde C_{lj}$ is given by~\eqref{a.def}\ , }
\added[id=OG]{\TechEdit{and} }with the help of the result~\eqref{eq: 4.9}, we can readily derive the average \replaced[id=OG]{total}{unsigned} density~\eqref{eq: 2.3}
\begin{equation}\label{n.result}
\begin{split}
\langle n(p)\rangle&\FiniteNeq\revision{\frac{N}{2\pi}\,\frac{\sqrt{\det R}}{c(p,p)}\,(1+\epsilon^2)}.
\end{split}
\end{equation}
\revision{
The factor $\sqrt{\det R}/c(p,p)$ is related to
the local curvature of the covariance kernel
through the second derivatives of $\log c$.
}

In \deleted[id=OG]{these} \added[id=OG]{expressions \eqref{npm.result}--\eqref{n.result}}, $R$ is defined \added[id=OG]{in Eq.\ \eqref{eq:R} above} and $\epsilon$ in Eq.~\eqref{eq: 5.9}. Equation~\eqref{a.def} connects them directly to the original covariance kernel, $\tilde C_{lj}(p)=c(p,p)\left.\partial_{q_l}\partial_{p_j}\log c(q,p)\right|_{q=p}$. Thus the formulas involving $\tilde C_{lj}$ and the formulas involving $c(q,p)$ are equivalent representations of the same result.

\revision{The \replaced[id=OG]{mean}{average} charge density}~\eqref{eq: 2.3b} \TechEdit{is}
\begin{equation}\label{rho.result}
\langle \rho(p)\rangle\FiniteNeq\revision{\frac{N}{\pi}\frac{\sqrt{\det R}}{c(p,p)}\epsilon}=\frac{N}{\pi }{\rm Im}\,\partial_{p_2}\partial_{q_1}\log c(q,p)|_{q=p}.
\end{equation}
We recall that only the integral over the latter one is topologically invariant which can be readily checked as it can be also written as a scalar triple product
\begin{equation}
\langle \rho(p)\rangle\FiniteNeq\frac{N}{2\pi i}[0,0,1]\left[\begin{array}{c} \partial_{q_1}\\ \partial_{q_2}\\0\end{array}\right]\times\left[\begin{array}{c} \partial_{p_1}\\ \partial_{p_2}\\0\end{array}\right]\log c(q,p)\biggl|_{q=p}
\end{equation}
when using the Hermiticity of $c(q,p)$ which results in $\partial_{p_2}\partial_{q_1}\log c^*(q,p)|_{p=q}=\partial_{q_2}\partial_{p_1}\log c(q,p)|_{p=q}$.

\section{\label{sec:example}Example of a Homogeneous Gaussian Random Matrix Field}

\MK{To illustrate \replaced[id=OG]{the significance of our results, \TechEdit{we consider the}}{what our results mean let us think of the simplest} class of \added[id=OG]{homogeneous} covariance \TechEdit{functions}, namely those \replaced[id=OG]{with}{which are homogeneous, in particular they are} \TechEdit{translation-invariant} \replaced[id=OG]{correlations}{so that}
\begin{equation}
c(q,p)=c(q-p,0)\equiv c_h(q-p)\ .
\end{equation}
The Hermiticity $c(q,p)=\TechEdit{c^*(p,q)}$ implies $c_h(q-p)=c_h^*(p-q)$ so that the first derivatives at $q=p$  are imaginary, i.e.,
\begin{equation}
\partial_lc_h(0)=\partial_{q_l}c_h(q-p)|_{q=p}=\partial_{q_l}\TechEdit{c_h^*}(p-q)|_{q=p}=-\partial_l \TechEdit{c_h^*}(0),
\end{equation}
and the second derivatives are real, i.e.,
\begin{equation}
\begin{split}
\partial_l\partial_k c_h(0)&=-\partial_{q_l}\partial_{p_k}c_h(q-p)|_{q=p}\\
&=-\partial_{q_l}\partial_{p_k}\TechEdit{c_h^*}(p-q)|_{q=p}=\partial_l\partial_k c_h^*(0).
\end{split}
\end{equation}
Hence, all $\tilde C_{lj}$ are real, cf.~\eqref{a.def}.}

\MK{This means that the \replaced[id=OG]{mean}{average} charge density $\langle \rho(p)\rangle=0$ vanishes identically. This is \replaced[id=OG]{an exact identity}{even true} for \replaced[id=OG]{any}{finite} matrix dimension $N$ because of the \deleted[id=OG]{exact} factorization~\eqref{eq: 4.6}.}

\MK{\replaced[id=OG]{The mean total}{In contrast, the average unsigned} density simplifies to
\begin{equation}
\begin{gathered}
\TechEdit{\langle n(p)\rangle\FiniteNeq\frac{N}{2\pi}}\\
\TechEdit{\times\sqrt{\partial_1^2\log c_h(0)\,\partial_2^2\log c_h(0)-(\partial_1\partial_2\log c_h(0))^2}}
\end{gathered}
\end{equation}
for the translation invariant case. As \replaced[id=OG]{expected,}{it should be} it is independent of the point $p$. It is essentially the square root of the Hessian determinant of the scalar function $\log c_h$ at $p=0$ \replaced[id=OG]{that is equal to the square root of the Gaussian curvature of the graph of the function $\mathop{\textrm{Re}}\log c_h$, which must be positive}{the curvature of the logarithm of the covariance function} at this point. The larger this curvature \deleted[id=OG]{is }the higher is the density of cones.
}

\section{\label{sec:discussion}Discussion}

We have derived the mean \replaced[id=OG]{total}{unsigned} density~\eqref{n.result} as well as the charge density~\eqref{rho.result} of zero-energy conical intersections in
two-parameter Gaussian\added[id=OG]{ chiral} random matrix fields in symmetry class AIII.  The
chiral block structure reduces the \replaced[id=OG]{collection of crossing points}{degeneracy condition} to the zero set of the
complex scalar field \(\det K(p)\).  Applying the Kac--Rice approach we 
obtained an expression for the  \replaced[id=OG]{total}{unsigned} density, which is a product of three terms.
The factor $N/(2\pi)$ is the density for \revision{an} uncorrelated model, discussed
in section \ref{sec: 3}. This \added[id=OG]{factor} contains the essential random matrix theory 
elements of our calculation, leveraging results from \FiniteN{\cite{ChalkerMehlig1998,MehligChalker2000,BD20,Fyodorov2018,ATTZ2020}}.

\MK{Using the covariances~\eqref{a.def},} the factor \revision{$\sqrt{\det R}/c(p,p)$} quantifies the sensitivity of the 
eigenvalues to variation of the parameters, $p_1$ and $p_2$. Up to this point, the results
are analogous to the calculation of the density \added[id=OG]{of intersections }for time-reversal invariant systems, modeled by
GOE matrices, treated in \cite{WilkinsonAustin1993_PRA_DensitiesDegeneracies}. 

However, in our calculation we find an additional factor, which depends upon a dimensionless 
parameter $\epsilon$\MK{, see~\eqref{eq: 5.9},} which quantifies the degree to which the correlation matrix 
of the random matrix field is \replaced[id=OG]{Hermitian}{Hermitean}, rather than symmetric. \New{The densities
of positive and negative \MK{orientations of the cones, seen in the winding of the vector fields around the cones,} are equal when $\epsilon=0$. This 
case applies when the correlation is real. } \MW{This happens, for example, when 
the random matrix model is translationally invariant in parameter space, so that
$c(p,p')$ is a function of $p-\TechEdit{p'}$\added[id=OG]{ only} \revision{(see Sec.~\ref{sec:example})}.

The present calculation determines only the one-point \replaced[id=OG]{d}{int}ensity.  It does not
determine the full point process of conical intersections, but the calculation 
can be extended to give some information about whether the degeneracies 
show short-distance repulsion \FiniteN{,} clustering \FiniteN{and to the geometry of the cone}. Every degeneracy in parameter 
space is surrounded by a small region where $\TechEdit{\lvert\lambda_{\rm min}\rvert}<\delta \lambda$ with some $\delta \lambda$ smaller than the mean level spacing which scales like $1/\sqrt{N}$ in the Gaussian case. 
In the limit as $\delta \lambda\to 0$, these regions are elliptical. It is possible to determine 
the \added[id=OG]{probability \TechEdit{density} function} (PDF) of the \deleted[id=OG]{axis} principal axis ratio \revision{$\nu$} for these ellipses. 
This calculation was previously~\cite{WilkinsonAustin1993_PRA_DensitiesDegeneracies} carried out for the case of degeneracies of GOE
matrices, where it was shown that the PDF is 
\begin{equation}
\label{eq: 6.1}
\revision{P(\nu)=\frac{8\nu(1-\nu^2)}{(1+\nu^2)^3}}
\end{equation}
(with \revision{$\nu<1$}). Comparison of the calculation in the present paper
with that work shows that the PDF of \revision{$\nu$} is the same as for 
\cite{WilkinsonAustin1993_PRA_DensitiesDegeneracies}, provided $\epsilon=0$. 
In \cite{WilkinsonAustin1993_PRA_DensitiesDegeneracies}
it was also shown that the cumulative radial distribution function for degeneracies, 
$Q(r)$, is quadratic as $r\to 0$ if \revision{$P(\nu)\sim\nu$ for $\nu\ll1$}.
A random scatter \MK{leads to a quadratic $Q(r)$} for $r\to 0$. \revision{We can therefore conjecture that} 
the degeneracies show neither attraction nor repulsion for small separation in
parameter space.  }

\begin{acknowledgments}
\FiniteN{We thank Eugene Kanzieper and Yan V. Fyodorov for independently pointing out that Eq.~\eqref{eq: 3.9} is exact for every $N\geq 1$.}
This work was partly funded by the German-Israeli Foundation within the project
Statistical Topology of Complex Quantum Systems (Grant No.~GIF
I-1499-303.7/2019) for (OG, TG and OS) and partly by the Australian Research Council via the Discovery Project grant DP25010255 (MK).
\end{acknowledgments}

\bibliography{sorsamp}

\end{document}